\documentclass[reprint, amsmath, amssymb, prl, aps,]{revtex4-2}
\usepackage{graphicx}
\usepackage{dcolumn}
\usepackage{bm}
\usepackage[utf8]{inputenc}
\usepackage[T1]{fontenc}
\usepackage{physics}
\usepackage{placeins}
\usepackage{color}
\usepackage{xr}
\usepackage[most]{tcolorbox}
\usepackage{tikz}
\usepackage{relsize}
\usepackage[normalem]{ulem}

\begin{document}

\preprint{APS/123-QED}

\title{From confined active rotors to vortex tripoles, self-rotating droplets with edge currents, and gyromers}

\author{Biswajit Maji\textsuperscript{1}}
\email{biswajit.maji@unito.it}
\author{Rahul Pandit\textsuperscript{2}}
\email{rahul@iisc.ac.in}
\affiliation{\textsuperscript{1}Department of Physics, University of Torino, Torino, Italy.
\textsuperscript{2}Centre for Condensed Matter Theory, Department of Physics, Indian Institute of Science, Bangalore, India
}

\date{\today}
\begin{abstract}
Soft confinement, in which a deformable droplet confines one fluid inside another, is important in many physical and biological settings, especially for active fluids. We develop a minimal model for confined active rotors and show that it yields intriguing and experimentally verifiable predictions, namely, self-assembled vortex tripoles, spontaneous droplet rotation and self-propulsion, an edge current, and, for strongly interacting fluids, droplet elongation into a gyromer. Our two-dimensional model couples an incompressible Navier-Stokes velocity with two scalar fields, one of which is driven by an active torque. 
\end{abstract}
\maketitle
\par{\textit{Introduction:}} The field of \textit{active matter} continues to grow rapidly, driven by exciting developments in experiments, numerical simulations, and theory. Active-matter systems, which consume energy to produce nonequilibrium states~\cite{ramaswamy2017active,marchetti2013hydrodynamics} with independently moving entities, include molecular motors~\cite{gao2015multiscale} and bacteria~\cite{berg2003rotary,wensink2012meso,chen2017weak}, bird flocks~\cite{bialek2012statistical} and fish schools~\cite{becco2006experimental}, crowds of people~\cite{bottinelli2016emergent} and vehicular traffic~\cite{helbing2001traffic}, and a host of other systems. Nonequilibrium states in such active-matter systems can exhibit striking properties, for instance, giant number fluctuations~\cite{ramaswamy2003active}, superdiffusion~\cite{stenhammar2013continuum}, spontaneous clustering~\cite{buttinoni2013dynamical}, swarming~\cite{cohen2014emergent,wittkowski2014scalar}, and dynamic self-organization~\cite{tan2022odd,riedel2005self}. The elucidation of the properties of such nonequilibrium states is at once interesting and challenging.

The confinement of liquids leads to several remarkable phenomena that continue to inspire studies, from nanoscales to mesoscales~\cite{wioland2013confinement,elgeti2015run}.  In particular, confinement -- soft or rigid -- has profound effects on active-matter systems. It can lead, \textit{inter alia}, to spontaneous symmetry breaking~\cite{singh2020interface} and the self propulsion of active-fluid droplets~\cite{sanchez2012spontaneous,kummel2013circular,nejad2023spontaneous,padhan2023activity,puggioni2023flocking}, spiral formation~\cite{wioland2013confinement} and vortex reversal~\cite{nishiguchi2025vortex} in confined bacterial suspensions, symmetric demixing patterns in systems of counterrotating robots~\cite{scholz2018rotating}. Active droplets can mimic cellular processes such as growth, division~\cite{zwicker2017growth}, and shape changes~\cite{peterson2021vesicle,vutukuri2020active}. Encapsulating bacteria or self-propelled colloids in droplets or vesicles often results in significant shape deformations~\cite{li2019shape,takatori2020active} and autonomous movement~\cite{padhan2023activity,ramos2020bacteria}. Active-fluid turbulence~\cite{alert2022active,pandit2025particles} is also modified in important ways, if the active fluid is confined [see, e.g., Refs.~\cite{puggioni2023flocking,padhan2023activity}], as are droplet fluctuations~\cite{kokot2022spontaneous} in a colloidal system with Quincke rollers~\cite{quincke1896ueber,melcher1969electrohydrodynamics,bricard2013emergence}. Biological systems often function in confined spaces, e.g., within cells, along membranes, or near crowded surfaces: bacteria and sperm show fascinating wall accumulation~\cite{elgeti2015run}, upstream swimming~\cite{hill2007hydrodynamic}, vortex motion~\cite{wioland2013confinement,tsang2015circularly}, and edge currents~\cite{yashunsky2022chiral,beppu2021edge,matsukiyo2024oscillating}. Many studies focus on rigid boundaries; but confinement in biological systems is often accomplished by soft and flexible boundaries, like membranes and biofilms, which can lead to rich and complex spatiotemporal evolution~\cite{ohta2017dynamics}. The exploration and characterization of such spatiotemporal evolution is an important challenge in active-fluid science.  We address this challenge by developing a minimal active-fluid model that allows us to show quantitatively that soft confinement in a system of active rotors leads to vortex tripoles~\cite{carton1994life}, inside self-rotating and self-propelling droplets with edge currents~\cite{beppu2021edge}, and, for strong fluid interactions, gyromers~\cite{gelvan2025hydrodynamic}. Our work is of direct relevance to recent experimental studies~\cite{liu2020oscillating,beppu2021edge,beppu2022exploring,beppu2024geometric,ienaga2026boundary}, where hydrodynamic interactions, geometry, and activity produce stable vortex assemblies,  persistent edge currents~\cite{yashunsky2022chiral,beppu2021edge,matsukiyo2024oscillating}, and gyromers~\cite{gelvan2025hydrodynamic}.
\begin{figure*}[htp]
  \includegraphics[width=1.0\textwidth]{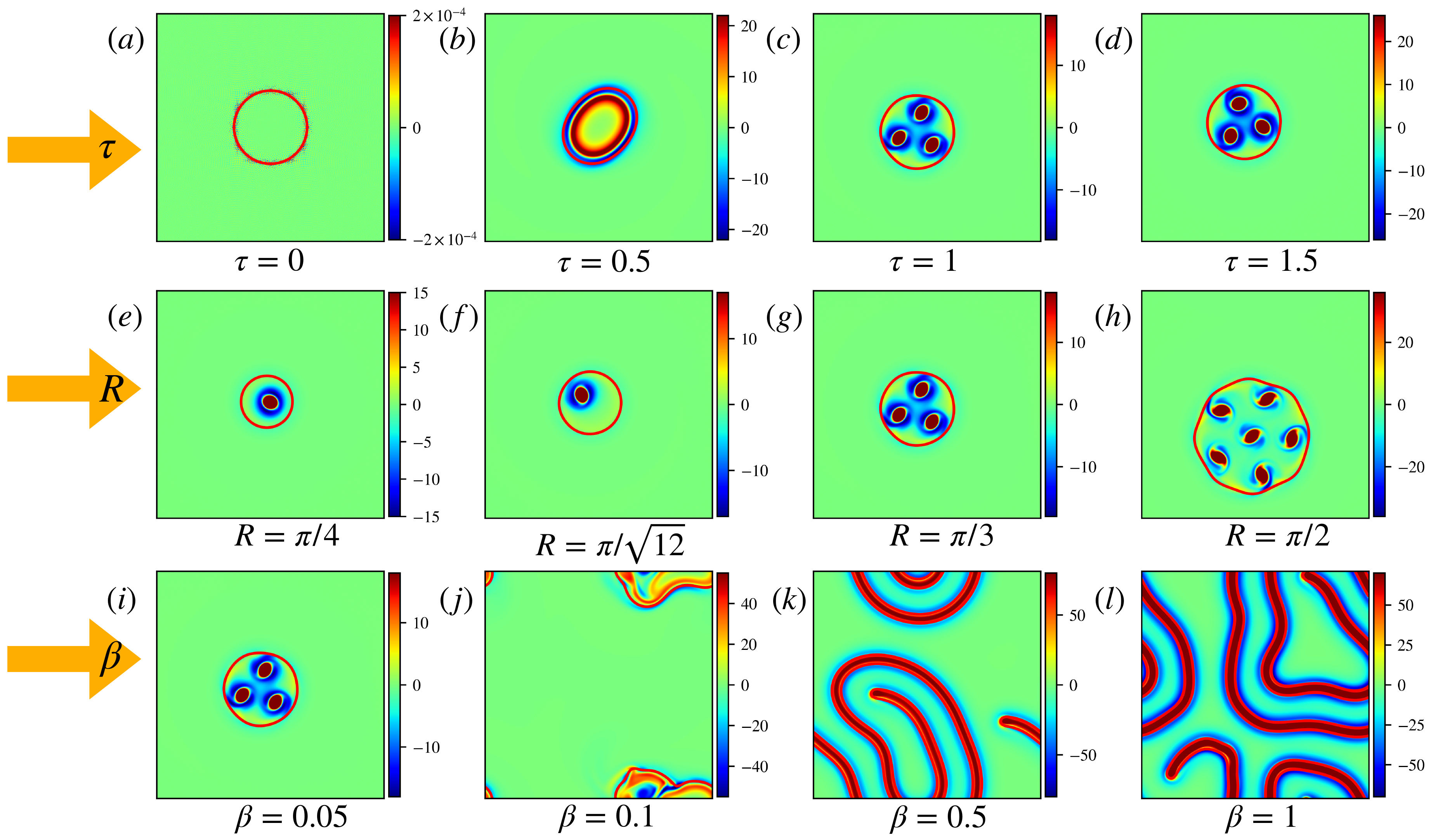} 
\caption{Pseudocolor plots of the vorticity $\omega$ overlaid with the $\phi=0$ contour (in red) at representative times showing (a)-(d) the activity dependence, for fixed radius $R=\pi/3$, with $\tau = 0, 0.5, 1,$ and $1.5$, (e)-(h) the radius dependence for fixed activity $\tau=1.0$, with $R=\pi/4, \pi/\sqrt{12}, \pi/3,$ and $\pi/2$, and  (i)-(l) the dependence on the coupling $\beta$ for fixed activity $\tau=0.8$ and radius $R=\pi/3$, with $\beta = 0.05, 0.1, 0.5,$ and $1$.
The full spatiotemporal evolution of these plots is given in the Appendix [Videos V1--V3].}
\label{fig:ptau}
\end{figure*}
\par{\textit{Model:}} We generalize the active-rotor Cahn-Hilliard-Navier-Stokes (ARCHNS) model~\cite{sabrina2015coarsening,maji2025emergent,maji2025vortex}, employed recently for rotor turbulence and tripole-vortex crystals~\cite{maji2025emergent,maji2025vortex}, to illuminate the effects of \textit{soft confinement} on a system of \textit{active rotors}\footnote{Active rotors are often called active spinners.}. In this model, an active-scalar field $\psi$ is positive in regions that are rich in counterclockwise ($CCW$) rotors, whereas it is negative where we have clockwise ($CW$) rotors; its activity is governed by an active torque $\bm{\tau}$. Soft confinement is introduced via 
another scalar field $\phi$ that is positive inside the droplet and negative outside it; both $\psi$ and $\phi$ are advected by the velocity field $\bm{u}$ of a two-dimensional (2D) Navier-Stokes fluid. Note that $\phi$ and $\psi$ are active in the fluid-dynamics sense~\footnote{Note that the term active has different connotations in the active-matter and fluid-dynamics communities; $\psi$ is active in both active-matter and fluid-dynamics senses.}, insofar as they act back upon $\bm{u}$. The following important control parameters govern the spatiotemporal evolution of droplets that emerge spontaneously in our model: $\tau$, the magnitude of the active torque that controls the activity; $\beta$, the strength of the $\phi-\psi$ interaction that favors the formation of regions in which these fields are large in magnitude and have the same signs~\cite{singh2020self,padhan2023activity}; the radius $R$ of the droplet at time $t=0$; the surface tensions $\sigma_1$ and $\sigma_2$ that enforce the soft confinement; the mobilities $M_1$ and $M_2$ and the interfacial widths $\epsilon_1$ and $\epsilon_2$; the kinematic viscosity $\nu$; and the friction coefficient $\alpha$. Specifically, we use the following model, with the free-energy functional $\mathcal F$:
\begin{eqnarray}
\mathcal{F}
=\int_\Omega[ \frac{3}{16} \{\frac{\sigma_1}{\epsilon_1}(\phi^2 - 1)^2 &+& \frac{\sigma_2}{\epsilon_2}(\psi^2 - 1)^2\}-\beta\phi\psi \nonumber \\
+\frac{3}{4}\{\sigma_1 \epsilon_1 |\nabla \phi|^2 &+& \sigma_2 \epsilon_2 |\nabla \psi|^2\}]\,; \label{eq:functional} \\
    \partial_t \phi + (\bm u \cdot \nabla) \phi &=& M_1 \nabla^2 \left( \frac{\delta \mathcal F}{\delta \phi}\right)\,;\label{eq:phi} \\
    \partial_t \psi + (\bm u \cdot \nabla) \psi &=& M_2 \nabla^2 \left( \frac{\delta \mathcal F}{\delta \psi}\right)\,;\label{eq:psi} \\
    \partial_t \omega + (\bm u \cdot \nabla) \omega &=& [\nu \nabla^2 \omega  \nonumber \\
    -\frac{3}{2}\sigma_1\epsilon_1\nabla\times\mathcal (\nabla^2\phi\nabla\phi)&-& \frac{3}{2}\sigma_2\epsilon_2\nabla\times\mathcal (\nabla^2\psi\nabla\psi)  \nonumber\\
    &-& \tau\nabla^2\psi -\alpha\omega]\,;\label{eq:omega} \\
    \nabla \cdot \bm u &=& 0\,;\\\label{eq:incom}
   \quad \bm \omega &=& (\nabla \times \bm u) = - \nabla^2 \Psi\,;\label{eq:poisson}
\end{eqnarray}
\begin{figure*}[htp]
  \includegraphics[width=1.0\textwidth]{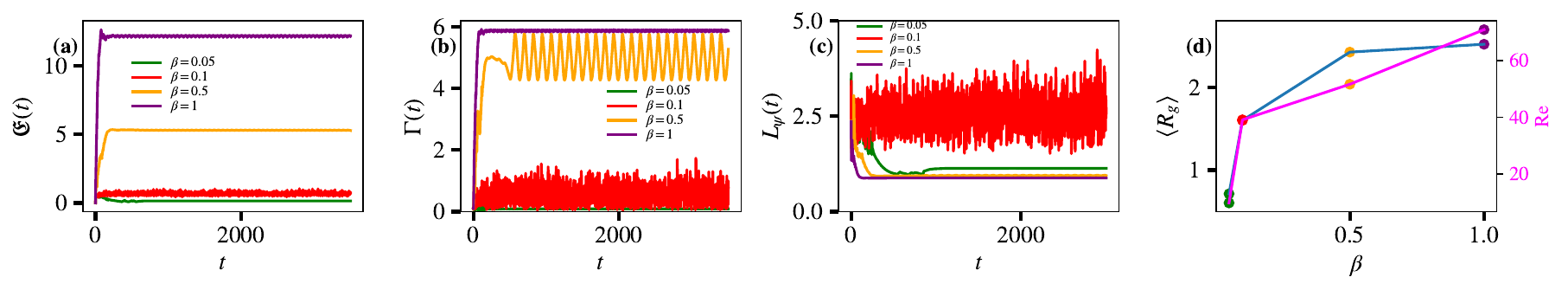}  
  \caption{Plots versus the time $t$ of (a) the energy $\mathfrak{E}(t)$, (b) the scaled perimeter $\Gamma(t)$, and (c) the coarsening-arrest length $L_\psi(t)$ for the coupling $\beta=0.05$ (green), $\beta=0.1$ (red), $\beta=0.5$ (orange), and $\beta=1$ (purple); $R=\pi/3$ and $\tau=0.8$.(d)  $\langle R_g \rangle$, versus activity $\beta$, showing the emergence of strongly deformed and elongated droplet states with initial radius $R=\pi/3$.}
\label{fig:ptime}
  \end{figure*}
  the activity depends on the torque $\bm{\tau} = \tau \hat{e}_z$ that is normal to the $xy$ plane~\footnote{In the velocity form of Eq.~\eqref{eq:omega}, the torque appears as $[\nabla \times \bm{\tau}\phi]$.} like the vorticity $\bm{\omega} = \omega \hat{e}_z$, which follows from the stream function $\Psi$ via the Poisson equation~\eqref{eq:poisson}; the constant fluid density $\rho = 1$. For simplicity we set $M\equiv M_1=M_2$, and $\epsilon\equiv\epsilon_1=\epsilon_2$, whence we obtain the non-dimensional parameters [see Table~\ref{tab:param} in Appendix] Re$\equiv L u_{rms}/{\nu}$, the Reynolds number, Cn$\equiv\epsilon/L$, the Cahn number, We$\equiv L u_{rms}^2/\sigma$, the Weber number, Pe$\equiv Lu_{rms} \epsilon/M\sigma$, the P\'eclet number, and $\tau'=\tau/u_{rms}^2$, the non-dimensionalized activity.
  
  \par{\textit{Initial Conditions and Boundary Conditions:}} At time $t=0$, we prepare the system with a stationary droplet, with radius $R$ and its center at $(x_{0,},y_{0,} )= (\pi,\pi)$:
\begin{eqnarray}
    \omega(x,y,t=0)&=& 0\,; \nonumber\\
 \phi(x,y,t=0)&=&\tanh{\left(\frac{R-\sqrt{(x-x_{0})^2 +(y-y_{0})^2  }}{\epsilon_1}\right)}\,; \nonumber \\
 \psi(\bm{x},t=0) &=& 
\begin{cases}
\psi_0(\bm{x}), & \text{for } |x| \leq R\,; \\
-1, & \text{for } |x| > R\,;
\end{cases}
\label{eq:init}
\end{eqnarray}
 $\psi_0(\bm{x})$ is a random variable drawn uniformly from the interval [-0.1, 0.1]. We use a square simulation domain, with side $2\pi$; and we employ  periodic boundary conditions in both spatial directions. We then carry out a pseudo-spectral direct numerical simulation (DNS) of Eqs.~\eqref{eq:functional}-\eqref{eq:poisson} as discussed in Refs.~\cite{maji2025emergent,maji2025vortex} and the Appendix. We have also performed a linear-instability analysis for Eqs.~\eqref{eq:functional}-\eqref{eq:poisson}, with Eq.~\eqref{eq:init} as the base flow; this analysis is given in the Appendix.
    
  \begin{figure*}[htp]
  \includegraphics[width=1.0\textwidth]{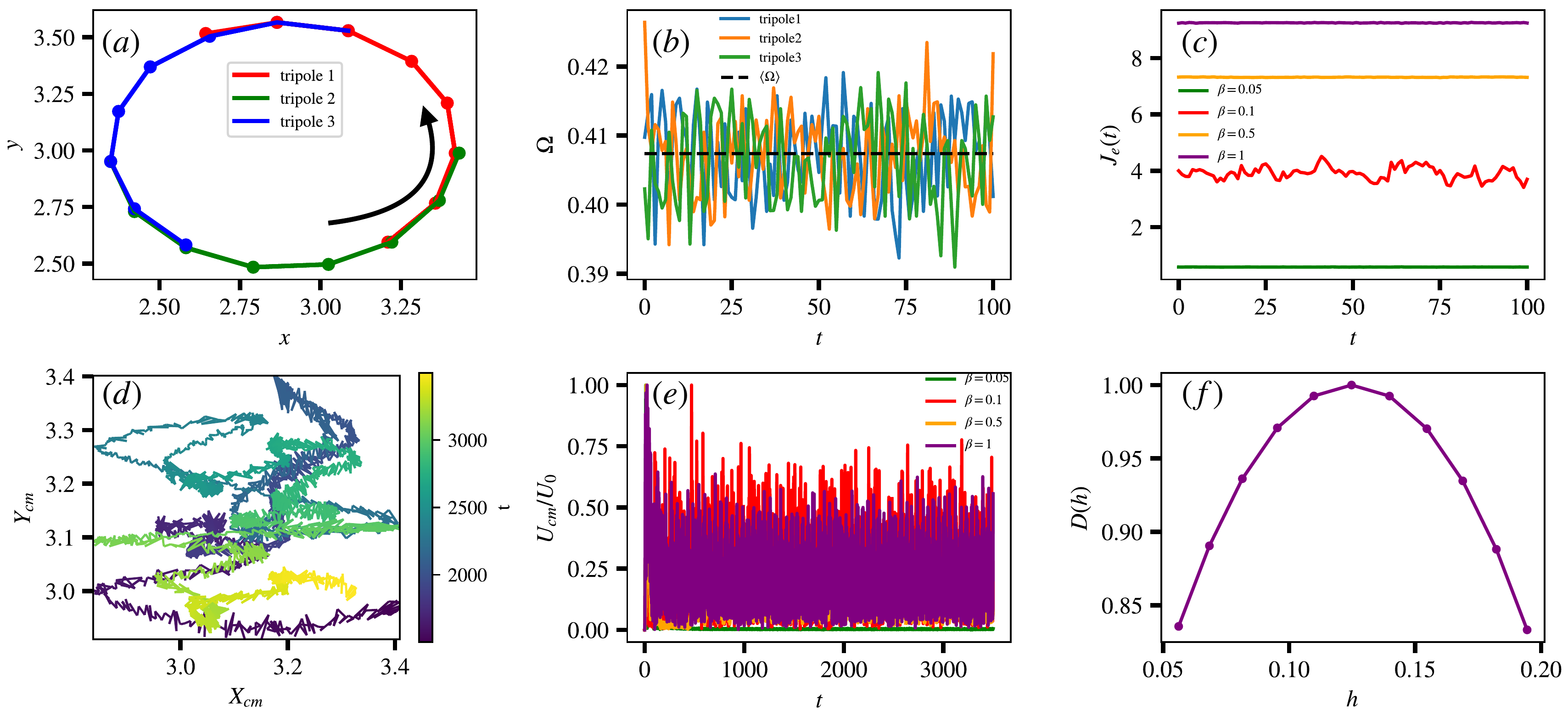}  
  \caption{In panels (a)–(c) $R=\pi/3$, $\tau=0.8$, $\beta=0.05$ [cf. Fig.~\ref{fig:ptau} (c)]. Plots of
(a) the approximately circular trajectories, inside the confining droplet, of the centers of the three vortex tripoles (the black arrow indicates the counterclockwise rotation of these centers) [see the video V4 in the Appendix and Fig.~\ref{fig:circular_motion} in the Appendix]. (b) The angular frequencies $\Omega(t)$ [see the Appendix], shown in blue, orange, and green for the three vortex tripoles; their mean value $\langle \Omega \rangle$ (dashed black line), provides evidence for synchronized tripole rotation, with minor fluctuations. (c) The edge current ${J}_e(t)>0$ [Eq.~\eqref{eq:current}] along the boundary. (d) The centre-of-mass trajectory of the self-propelling droplet. (e) The time series of the scaled center-of-mass speed $U_{cm}/U_0$, which shows considerable temporal fluctuations. (f) The multifractal spectrum of $D(h)$ of the center-of-mass speed in (d). In panels (d–f): $R=\pi/3$, $\tau=0.8$, and $\beta=1$.
}
  \label{fig:motion}
  \end{figure*}
\par{\textit{Results:}} The activity injects energy into the system continuously; and the soft confinement yields a droplet that suppresses the active-rotor-turbulence cascade studied in Ref.~\cite{maji2025emergent}. The competition between the active injection, dissipation, friction, and interfacial confinement leads to the self-organization of vortex tripoles~\cite{van1989tripolar,kloosterziel1991experimental,carton1994life,kizner2004tripole,van2022spontaneous,van2024vortex,maji2025vortex} inside a droplet that rotates spontaneously and exhibits edge currents along the fluctuating droplet boundary. The three panels in Fig.~\ref{fig:ptau} show how the initial droplet evolves as we change $\tau$, $R$, and $\beta$, respectively (with other parameters fixed at representative values). Figures~\ref{fig:ptau} (a)-(d) demonstrate that, as $\tau$ increases beyond a threshold value ($\tau \simeq 0.5$), vortex tripoles are created within the droplet; the number of tripoles saturates with increasing $\tau$, but rises as we enlarge the radius $R$ [Figs.~\ref{fig:ptau} (e)-(h)]. An augmentation of $\beta$ results in an enhancement of Re that leads, in turn, to the unravelling of the droplet into a ramified structure~\footnote{The droplet does not break into smaller droplets because we choose the surface tensions to be large enough to disfavor such droplet break-up.}, with a large radius of gyration $R_g$ and perimeter $\Gamma$ [Figs.~\ref{fig:ptau} (i)-(l); for velocity vectors see Fig.~\ref{fig:subvel} in the Appendix]; we suggest that this structure is a continuum version of a gyromer, which has been discussed recently~\cite{gelvan2025hydrodynamic}. The spatiotemporal evolution of these structures is given in the videos V1-V3 in the Appendix.

\textcolor{black}{At sufficiently large $\beta$, the coupling term $-\beta\phi\psi$ confines active rotors to the droplet interface, enhancing the interfacial gradients of $\psi$ and the associated active vorticity generation through $-\tau\nabla^2\psi$. The resulting asymmetric vorticity distribution drives tangential flows and hydrodynamic stresses that destabilize the circular droplet, leading to deformation and ultimately spontaneous propulsion [Fig.~\ref{fig:ptau}(i--l)]. Thus, $\beta$ provides direct control over active--interface coupling and it governs the extent of activity-induced interfacial remodeling. This mechanism is consistent with experimental observations of active stresses driving interfacial deformation and the emergence of geometry-dependent protrusions in active fluid droplets~\cite{sessa2026interfacial,patel2023fluid,xu2023geometrical,adkins2022dynamics}.}
To characterize the spatiotemporal evolution of the active-spinner droplet, we obtain the fields $\phi(\bm{r},t)$, $\psi(\bm{r},t)$, and $\bm{u}(\bm{r},t)$ and their spatial Fourier transforms $\hat{\phi}(\bm{k},t)$,  $\hat{\psi}(\bm{k},t)$, and $\hat{\bm{u}}(\bm{k},t)$, where $\bm{k}$ is the wave vector, from our DNS; and thence we calculate the fluid energy $\mathfrak{E}(t)$, the normalized excess perimeter $\Gamma(t)$, the characteristic domain scale $L_\psi(t)$ associated with the $\psi$ field, the edge current $J_e(t)$, the propulsion speed $U_{\mathrm{CM}}(t)$ of the center-of-mass of the droplet, and the mean radius of gyration $\langle R_g \rangle$, which are defined as follows:
\begin{eqnarray}
\mathfrak{E}(t)&\equiv&\sum_k \mathcal{E}(k,t)\,;\label{eq:energy}\\
\Gamma(t)&\equiv&\frac{S(t)}{S_0(t)}-1\,;\label{eq:perimeter}\\
L_\psi(t)&\equiv&\frac{\sum_k\mathcal{S}_\psi(k,t)}{\sum_k k\mathcal{S}_\psi(k,t)}\,;\label{eq:lpsi}\\
J_e(t)&\equiv&\frac{1}{N_{\mathcal{I}}}\sum_{(x_i,y_j) \in\mathcal{I}}[u_{ij}\left(-\frac{y_j - \pi}{r_{ij}}\right)\nonumber \\
&+& v_{ij}\left(\frac{x_i - \pi}{r_{ij}}\right)] \,;\label{eq:current}\\
U_{cm}(t)&\equiv&\left[\sum_{i=1}^{2}\left(\sum_{\bm{x},\, \phi(\bm{x},t)>0}u_i(\bm{x},t)\right)^2\right]^{1/2}\,;\label{eq:ucm}\\
\langle R_g \rangle &\equiv& \left\langle \sqrt{\frac{\int \phi(\bm{r})|\bm{r}-\bm{r}_{cm}|^2d\bm{r}}{\int \phi(\bm{r})d\bm{r}}} \right\rangle\,;\label{eq:rgyr}
\end{eqnarray}
here, $\mathcal{E}(k,t)$ is the fluid-energy spectrum, $k$ is the wavenumber, $S(t)$ is the droplet perimeter and $S_0(t)$ is the perimeter of a circle with the same area~\cite{pal2016binary}, $\mathcal{S}_\psi(k,t)$ is the spectrum for the field $\psi$, $\mathcal I$ denotes the interfacial region with $N_{\mathcal{I}}$ collocation points, and the subscript $cm$ stands for center-of-mass [see the Appendix for details].

Figures~\ref{fig:ptime}(a)-(c) present, respectively, plots of $\mathfrak{E}(t)$, $\Gamma(t)$, and $L_\psi(t)$ [Eqs.~\eqref{eq:energy}-\eqref{eq:lpsi}], for various values of $\beta$, $R=\pi/3$, and for the activity fixed at the representative value $\tau=0.8$. After initial transients, all these quantities fluctuate about their average values: specifically, the means of $\mathfrak{E}(t)$ and $\Gamma(t)$ increase with increasing $\beta$, whereas the mean of $L_\psi(t)$ decreases. This is a direct consequence of the enhancement of  turbulence, because the Reynolds number Re is amplified as $\beta$ grows [right axis of Fig.~\ref{fig:ptime}(d)]. This growth of turbulence leads, in turn, to the unraveling of the droplet, which is reflected in a sharp increase in the mean radius of gyration $\langle R_g \rangle$ at $\beta \simeq 0.1$ [Eq.~\eqref{eq:rgyr} and the left axis of Fig.~\ref{fig:ptime}(d)], indicating a transition from a nearly circular to an elongated self-propelled droplet~\cite{nejad2023spontaneous}, which is reminiscent of the gyromers discussed recently~\cite{gelvan2025hydrodynamic}. Note that the reduction of the average value of $L_\psi(t)$, as we increase $\beta$, is a signature of the turbulence-induced suppression of phase separation [see Refs.~\cite {perlekar2017two,padhan2025cahn} for conventional  binary-fluid turbulence].

Motivated by experiments on the circular motion of confined asymmetric active particles~\cite{kummel2013circular}, we investigate the dynamics of vortex tripoles inside our active-fluid droplet. We find that these tripoles follow persistent and approximately circular trajectories; and they rotate counterclockwise along the droplet boundary, with nearly identical angular velocities $\Omega$ [Figs.~\ref{fig:motion}(a) and (b) and the Appendix]. The boundary-localized rotation naturally raises the intriguing question whether the circulating tripoles generate an edge current, of the type observed in bacterial vortex states~\cite{beppu2021edge,nishiguchi2025vortex}. To answer this question, we compute $J_e(t)$ [Eq.~\eqref{eq:current}], which we plot in Fig.~\ref{fig:motion}(c); for all the values of $\beta$ we consider. This $J_e(t)$ fluctuates about its mean value, which is positive; and it provides compelling evidence for a robust chiral edge current that is generated by the rotating vortex tripoles.

Not only does our active-rotor droplet spin, but it also self propels: Fig.~\ref{fig:motion}(d) shows the trajectory of the center-of-mass ($cm$) of such a droplet. This trajectory looks chaotic and is reminiscent of the self-propulsion of a droplet in an active-fluid system~\cite{padhan2023activity}. To quantify this motion of the $cm$, we plot its speed $U_{cm}(t)/U_0$ [Eq.~\eqref{eq:ucm}], normalized by its maximal value $U_0$, in Fig.~\ref{fig:motion}(e). This shows strong fluctuations, 
especially as $\beta$ increases. We then compute the multifractal spectrum $D(h)$ [Fig.~\ref{fig:motion}(f)] of the time series in Fig.~\ref{fig:motion}(e); the considerable breadth of this spectrum provides clear evidence of multifractality of the fluctuations in $U_{cm}(t)/U_0$.\\
 \par{\textit{Discussion and Conclusions:}} We have carried out a systematic study of our model~\eqref{eq:functional}-\eqref{eq:poisson} and shown that it leads to vortex tripoles inside a droplet, which exhibits spontaneous rotation and self-propulsion, an edge current, and droplet elongation into a gyromer, for large $\beta$. i.e., strongly interacting scalar fields $\phi$ and $\psi$. We discuss below the relation of our work to earlier studies.
 
 Vortex tripoles were  first seen in DNSs of 2D fluid turbulence~\cite{legras1988high}. They were then shown to arise from a barotropic instability of isolated, circular vortices; this was obtained in rotating tanks with fluids~\cite{van1989tripolar,carton1994life}. Tripoles have subsequently been identfied in the eyes of storms [see, e.g., Ref.~\cite{kuo2008vortex}], at the poles of Jupiter, by measurements on the Juno spacecraft~\cite{li2020modeling}, in oceans, e.g., in the variability of the sea-surface temperature in subpolar gyres~\cite{chepurin2012subarctic} and in the Bay of Biscay~\cite{pingree1992three,kizner2004tripole}, and in plasmas~\cite{okamoto2003experimental}. Multi-vortex states have been found in active-magnetic-roller suspensions~\cite{han2024manipulation}; and confined active fluids have been shown to exhibit remarkable collective behaviors and vortical excitations, which include vortex pairing [see, e.g., Refs.~\cite{beppu2021edge,beppu2022exploring}]. Vortex tripoles have been found in recent theoretical and numerical studies of an instability-driven 2D fluid model~\cite{van2022spontaneous,van2024vortex} and a 2D active-spinner fluid model~\cite{maji2025vortex}. To the best of our knowledge, vortex tripoles have not been so far in experiments on active-fluid systems.
 
Rotational motion has been found in a large variety of active-fluid systems, such as: the self-assembly of magnetotactic bacteria in a droplet into a rotary motor~\cite{vincenti2019magnetotactic}; circular motion  in asymmetric self-propelling colloids~\cite{kummel2013circular} and active droplets~\cite{nejad2023spontaneous}; confinement-induced vortices~\cite{wioland2013confinement} and vortex reorganization~\cite{nishiguchi2025vortex}, in bacterial suspensions, turbulence~\cite{puggioni2023flocking}, in a system of microswimmers, and edge currents in chiral active systems~\cite{scholz2018rotating,beppu2021edge,beppu2022exploring}. Hydrodynamic interactions between confined active rotors can also lead to oscillations ~\cite{liu2020oscillating} and the formation of large organized structures such as gyromers~\cite{gelvan2025hydrodynamic}. 

Our work uncovers a new seam in this rich research terrain, of vortical structures interacting with confining boundaries, by examining the interplay of soft confinement, induced by gradients in the scalar field $\phi$, the self-assembled vortex tripoles, engendered by the active scalar field $\psi$ and the torque $\bm{\tau}$, and the fluid velocity $\bm{u}$. The specific predictions we make for the spatiotemporal evolution of these fields, the rotation of the droplet, the emergent edge current, and the formation of a gyromer should be verifiable experimentally if soft confinement is included in active-rotor systems~\cite{quincke1896ueber,melcher1969electrohydrodynamics,bricard2013emergence,sabrina2015coarsening,scholz2018rotating,beppu2021edge,maji2025emergent}.
Already we can identify qualitative similarities between our results in Figs.~\ref{fig:ptime} and \ref{fig:motion} and the oscillating edge flows seen, e.g., in Refs.~\cite{liu2020oscillating,ienaga2026boundary} for confined active rotors,  pairing orders (but not tripoles) in confined bacterial vortices observed, e.g., in Refs.~\cite{beppu2021edge,beppu2022exploring,beppu2024geometric,singh2025dynamic,ienaga2026boundary}, and the emergence of gyromers that have been discussed recently in Ref.~\cite{gelvan2025hydrodynamic}.\\
\par{\textit{Acknowledgments:}} \textcolor{black}{We thank N.B. Padhan for developing the code and for detailed discussions}.	We also thank A. Jayakumar for discussions, the Anusandhan National Research Foundation (ANRF), the Science and Engineering Research Board (SERB), and the National Supercomputing Mission (NSM), India, for support,  and the Supercomputer Education and Research Centre (IISc) for computational resources. \textcolor{black}{B.M. gratefully acknowledges the INFN Torino project \textbf{FieldTurb} for its support and hospitality during his visit to 
Professor Guido Boffetta.}
\bibliography{main}
\section*{Appendix}
\renewcommand{\theequation}{S\arabic{equation}}
\renewcommand{\thefigure}{F\arabic{figure}}
\setcounter{equation}{0}
\setcounter{figure}{0}
\textcolor{black}{We employ a $2\pi \times 2\pi$ square domain, with periodic boundary conditions in both $x$ and $y$ directions. This allows us to solve the PDEs~\eqref{eq:functional}-\eqref{eq:poisson} via a pseudospectral direct numerical simulation (DNS) with $N^2$ collocation points; this pseudospectral method evaluates derivatives in Fourier space and products in physical space, and it uses the $N/2$ rule for dealiasing~\cite{canuto2007spectral,padhan2024novel}. The semi-implicit ETDRK-2 method~\cite{cox2002exponential} is well-suited for our time integration. We have developed a CUDA C code that is optimized for the Nvidia GPU A100 processor. The parameter values that we use in our DNS are as follows: $N=512$, $M=0.001$, $\epsilon=0.0367$, $\sigma_1=1$, $\sigma_2=4$, $\nu=0.01$, and $\alpha=0.5$, whence we obtain the nondimensional parameters that are listed in Table~\ref{tab:param}.}\\
\begin{table}[htp]
    \centering
\renewcommand{\arraystretch}{1.2} 
\begin{tabular}{|c|c|c|c|c|c|} 
 \hline
   $\tau$ & $\beta$ & $R$   &  $\tau'$ & $\alpha'$   & $Re$    \\ 
 \hline
  0 & 0.05 & $\pi/3$  & 0 & $\infty$ & $10^{-7}$ \\
  \hline
  0.5 & 0.05 & $\pi/3$ & 0.61 & 0.50 & 37.45   \\ 
  \hline
  1 & 0.05 & $\pi/3$ &  2.06 & 0.35 & 11.86 \\
  \hline 
  1.5 & 0.05 & $\pi/3$  & 1.29 & 0.14 & 18.30 \\
  \hline
  1 & 0.05 & $\pi/4$ &  5.18 & 0.90 & 7.69 \\
  \hline
  1 & 0.05 & $\pi/\sqrt{12}$  & 5.31 &  0.92 & 7.55 \\
  \hline
  1 & 0.05 & $\pi/3$ &  2.06 & 0.35 & 11.86 \\
  \hline
  1 & 0.05 & $\pi/2$  & 0.96 & 0.19 & 20.16 \\
  \hline
  0.8 & 0.05 & $\pi/3$  & 2.72 &  0.61 & 9.82 \\
  \hline
  0.8 & 0.1 & $\pi/3$  & 0.57 & 0.23 & 39.07 \\
  \hline
  0.8 & 0.5 & $\pi/3$ & 0.07 & 0.01 & 51.59 \\
  \hline
  0.8 & 1.0 & $\pi/3$  & 0.03 & 0.007 & 70.81 \\
  \hline
\end{tabular}
\caption{{Table of the values of the non-dimensional parameters, for different values of $\tau,\,R$, and $\beta$ [columns 1, 2, and 3]:} the non-dimensionalised activity $\tau'=\tau/u_{rms}^2$ and friction $\alpha'=\alpha L /u_{rms}$, where $u_{rms}$ is the root-mean-square velocity and $L$ is the integral length scale [Eq.~\eqref{eq:lpsi}]; the Cahn number $Cn_1\equiv Cn_2 \equiv \epsilon/L $; the Weber number $We_2 \equiv L u_{rms}^2/\sigma_2$, $We_1 \equiv L u_{rms}^2/\sigma_1$; the P\'eclet number $ Pe_2 \equiv Lu_{rms} \epsilon/M\sigma_2$, $ Pe_1 \equiv Lu_{rms} \epsilon/M\sigma_1$ ; and the Reynolds number $Re \equiv L u_{rms}/\nu$.}
 \label{tab:param}
\end{table} \\
\begin{figure}[htp]
    \centering
    \includegraphics[width=1.0\linewidth]{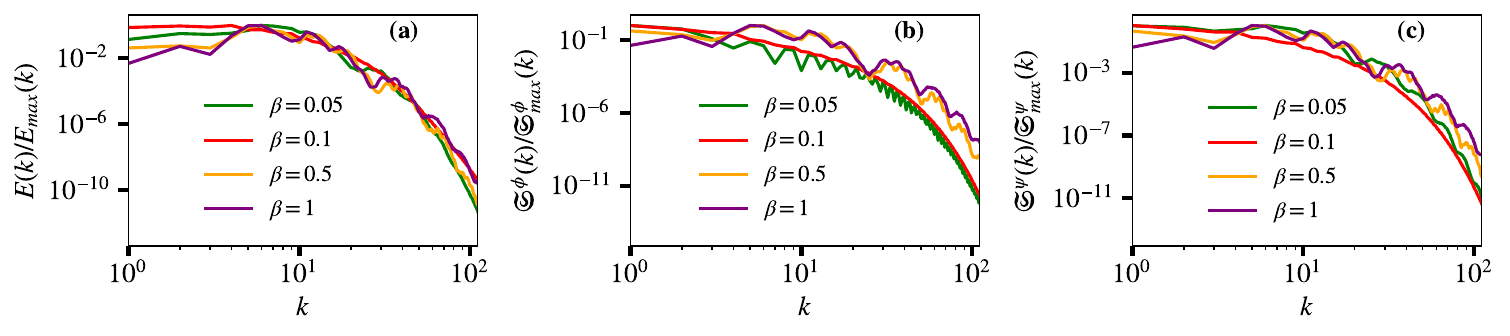}
    \caption{Log-log plots versus the scaled wavenumber $k$ of (a) $E(k)/E_{max}(k)$, (b) $\mathfrak{S}^\phi(k)/\mathfrak{S}^\phi_{max}(k)$, and (c) 
    $\mathfrak{S}^\psi(k)/\mathfrak{S}^\psi_{max}(k)$ [Eq.~\eqref{eq:Lpsi}, where the subscript $max$ stands for maximal value.}
    \label{fig:spectra_energy}
\end{figure}
\begin{figure*}[htp]
    \centering
    \includegraphics[width=1.0\linewidth]{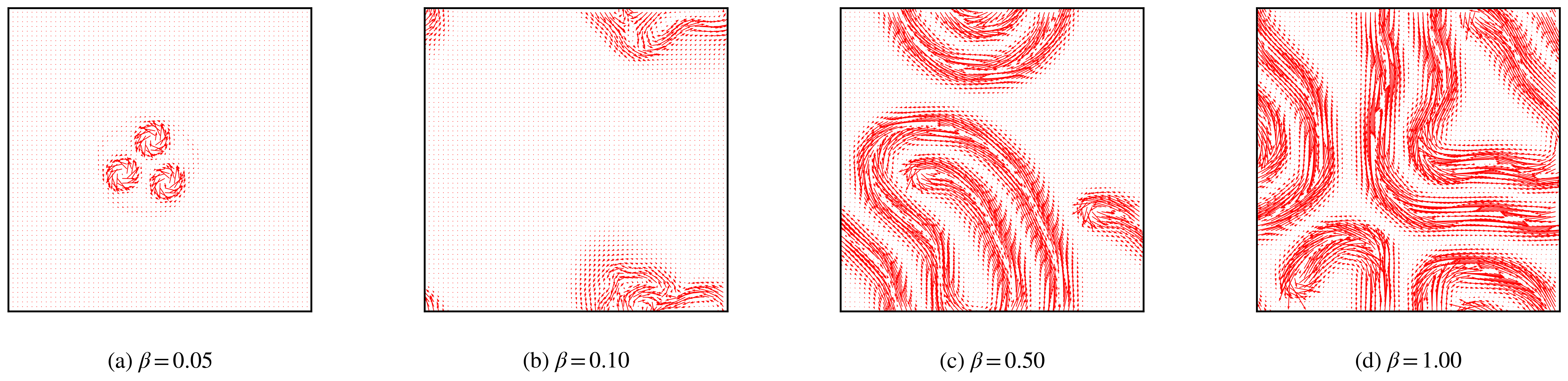}
    \caption{Quiver plots of the velocity vector fields inside the droplet for (a) $\beta=0.05$, (b) $\beta=0.10$, (c) $\beta=0.50$, and (d) $\beta=1.00$ corresponding, respectively, to the pseudocolor plots of the vorticity in Figs.~\ref{fig:ptau} (i), (j), (k), and (l). The spatiotemporal evolution is given in  see the video  V5 in the Appendix.}
    \label{fig:subvel}
\end{figure*}
\begin{figure*}[htp]
    \centering
    \includegraphics[width=1.0\linewidth]{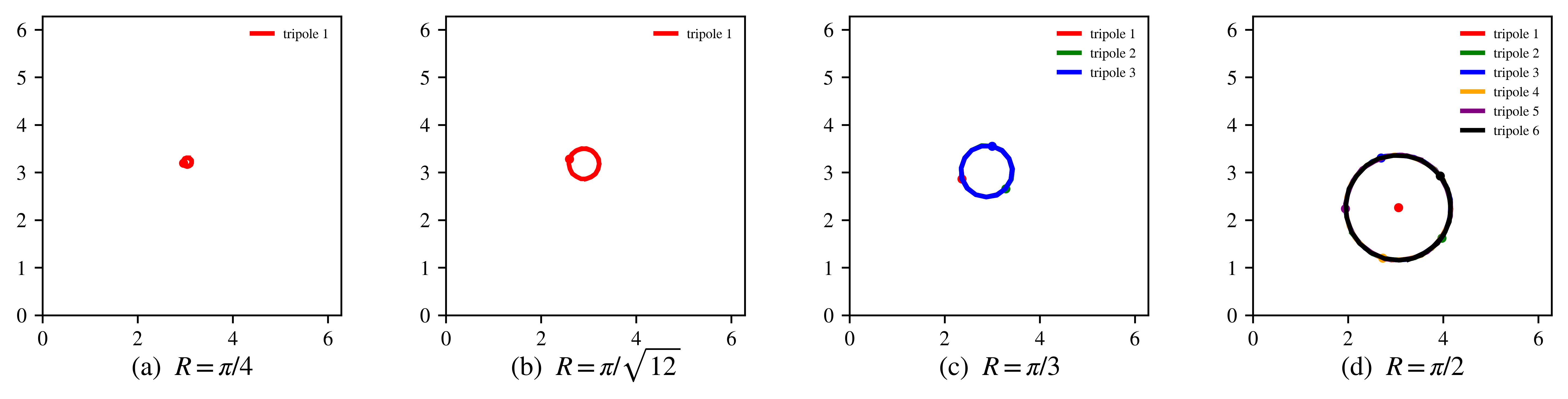}
    \caption{Circular (almost synchronous) motion of vortex-tripole centers inside a droplet with the initial droplet radius (a) $R=\pi/4$, (b) $R=\pi/\sqrt{12}$, (c)  $R=\pi/3$, and (d)  $R=\pi/2$ (see 
    the video V4 in the Appendix).}
    \label{fig:circular_motion}
\end{figure*}
The fluid-velocity $\bm{u}$ and the scalar fields $\phi$ and $\psi$ can be characterized by the following spectra (tildes denote spatial Fourier transforms and the wave-vector $\bm{k}$ has magnitude $k$):
\begin{eqnarray}
   \mathcal{E}(k,t)&\equiv&\frac{1}{2}\sum_{k'= k-1/2}^{k'= k+ 1/2}|\tilde{\bm{u}}(\bm{k}',t)|^2; \; E(k) \equiv \langle \mathcal{E}(k,t) \rangle_t\,;\label{eq:Ek} \nonumber \\
   \mathfrak{E}(t) &\equiv&\sum_k \mathcal{E}(k,t)\,;\quad L\equiv \frac{\sum_k k^{-1}E(k)}{\sum_k E(k)}\,; \label{eq:EtL} \nonumber \\
   \mathcal{S}^\phi(k,t)&\equiv&\frac{1}{2}\sum_{k'= k-1/2}^{k'= k+ 1/2}|\tilde{\phi}(\bm{k}',t)|^2; \; \mathfrak{S}^\phi(k) \equiv \langle \mathcal{S}^\phi(k,t) \rangle_t\,; \label{eq:Skphi} \nonumber \\
   \mathcal{S}^\psi(k,t)&\equiv&\frac{1}{2}\sum_{k'= k-1/2}^{k'= k+ 1/2}|\tilde{\psi}(\bm{k}',t)|^2; \; \mathfrak{S}^\psi(k) \equiv \langle \mathcal{S}^\psi(k,t) \rangle_t\,; \label{eq:Skpsi} \nonumber \\
  L_\phi(t)&\equiv&\frac{\sum_k\mathcal{S}_\phi(k,t)}{\sum_k k\mathcal{S}_\phi(k,t)}\,; \quad \langle L_{\phi} \rangle \equiv \frac{\sum_k \mathfrak{S}^\phi(k)}{\sum_k k \mathfrak{S}^\phi(k)}\,; \label{eq:Lphi}\nonumber \\
   L_\psi(t)&\equiv&\frac{\sum_k\mathcal{S}_\psi(k,t)}{\sum_k k\mathcal{S}_\psi(k,t)}\,; \quad \langle L_{\psi} \rangle \equiv \frac{\sum_k \mathfrak{S}^\psi(k)}{\sum_k k \mathfrak{S}^\psi(k)}\,.
   \label{eq:Lpsi}
\end{eqnarray}
Log-log plots of the spectra $E(k),\,\mathfrak{S}^\phi(k)$, and $\mathfrak{S}^\psi(k)$ are given in Fig. F1.

In Fig.~\ref{fig:ptau} we had shown via pseudocolor plots of $\omega$ how the droplet becomes ramified as we increase $\beta$, the strength of the interaction between the scalar fields $\phi$ and $\psi$. It is instructive to see the velocity vector field that is associated with these plots; these are given via quiver plots in Fig.~\ref{fig:subvel} for different values of $\beta$. Clearly, increasing $\beta$ enhances the active flow, leading to strong internal circulation and progressive elongation of the droplet. At $\beta=1$, the ramified droplet exhibits coherent self-propelled motion, while the trailing edge undergoes persistent oscillatory deformation driven by the competition between active stresses and interfacial tension [see the videos V3 and V5 in the Appendix and cf. the gyromer discussed in Ref.~\cite{gelvan2025hydrodynamic}]. 

\textit{Vortex Tracking and Analysis:} Our system is defined on a 2D periodic domain $L_x = L_y = 2\pi$; the spatial coordinates are $(x,y)$. Given the vorticity $\omega(x,y,t)$ and the phase field $\phi(x,y,t)$, which identifies the droplet region,
we track the vorticity inside the droplet as follows:
We define the binary mask
\begin{equation}
\mathcal{M}(x,y,t) =
\begin{cases}
1, & \phi(x,y,t) > 0, \\
0, & \text{otherwise};
\end{cases}
\end{equation}
the mean vorticity inside the droplet is, therefore, 
\begin{equation}
\langle \omega \rangle_{\mathrm{in}}(t)
= \frac{\int \omega(x,y,t)\, {\mathcal{M}}(x,y,t)\, dx\,dy}
{\int {\mathcal{M}}(x,y,t)\, dx\,dy}\,,
\end{equation}
whereas outside the droplet it is
\begin{equation}
\langle \omega \rangle_{\mathrm{out}}(t)
=\frac{\int \omega(x,y,t)\, [1 - \mathcal{M}(x,y,t)]\, dx\,dy}
{\int [1 - {\mathcal{M}}(x,y,t)]\, dx\,dy}.
\end{equation}
The total mean vorticity over the whole domain 
\begin{equation}
\langle \omega \rangle(t)
=\frac{1}{L_x L_y}
\int \omega(x,y,t)\, dx\,dy
\end{equation}
vanishes by virtue of our numerical scheme, which imposes a zero mean velocity.

Let there be $\mathcal{N}$ vortex tripoles inside a droplet; we identify the positions of the centers of these vortex tripoles  $\mathbf{r}_\ell(t) = (x_\ell(t), y_\ell(t))$,
with $1\leq \ell\leq \mathcal{N}$, as local maxima of the masked vorticity magnitude $|\omega(x,y,t)| \, \mathcal{M}(x,y,t)$,
subject to a minimum-separation constraint to avoid multiple detections of the same vortex.
We define the instantaneous center of rotation of the assembly of tripoles as follows:
\begin{equation}
\mathbf{R}_c(t) = (X_c(t), Y_c(t))
=\frac{1}{\mathcal{N}} \sum_{\ell=1}^{\mathcal{N}} \mathbf{r}_\ell(t)\,.
\end{equation}
The angular velocity of the tripole $\ell$, about this instantaneous center of rotation, is 
\begin{equation}
\omega_\ell(t)
\equiv \frac{(x_\ell - X_c)\,\dot{y}_\ell - (y_\ell - Y_c)\,\dot{x}_\ell}
{(x_\ell - X_c)^2 + (y_\ell - Y_c)^2}.
\end{equation}
where $\mathbf{v}_\ell \equiv (\dot{x}_\ell, \dot{y}_\ell)$ is the instantaneous velocity of the center of this tripole and the overdot denotes a time derivative. If we have a well-defined (not ramified) droplet, we find that the tripole
centers rotate in nearly perfect synchrony with [see Figs.~\ref{fig:motion} (b) and \ref{fig:circular_motion}] with
\begin{equation}
\omega_1 \simeq \omega_2 \simeq \ldots \omega_\mathcal{N} = \Omega\,.
\end{equation}
\par{\textit{Videos:}}
The following videos show the spatiotemporal evolution of the pseudocolor plots in Figs. 1, 3, F2, and F3. 
\begin{itemize}
\item Video V1: This shows the spatiotemporal evolution of pseudocolor renderings [cf. Figs. 1 (a)-(d)] of the fields  $\omega$  for $\tau=0,0.5,1, 1.5$, $\beta=0.01$ and $R=\pi/3$. \textcolor{blue}{\url{https://youtu.be/0f3vgTkMRC8}}
\item Video V2: This shows the spatiotemporal evolution of pseudocolor renderings [cf. Figs. 1 (e)-(h)] of the fields  $\omega$ for $\tau=1$, $\beta=0.01$ and $R=\pi/16,\pi/12,\pi/3$ and $R=\pi/2$. \\
\textcolor{blue}{\url{https://youtu.be/k3XnWh9fJkE}}
\item Video V3: This shows the spatiotemporal evolution of pseudocolor renderings [cf. Figs. 1 (i)-l] of the fields  $\omega$, for $\tau=0.8$, $R=\pi/3$, and $\beta=0.01,\,0.1,\,0.5$, and $\beta=1$ .\\
\textcolor{blue}{\url{https://youtu.be/RkzHSyKKrwQ}}\\
\item Video V4: This shows the steady state circular rotation of different $R$ for $\tau=1$, $\beta=0.01$, and $R=\pi/16,\pi/12,\pi/3$, and $R=\pi/2$ [cf. Fig. F3].\\
\textcolor{blue}{\url{https://youtu.be/JeNyz8yzKy8}}

\item Video V5: This shows the spatiotemporal evolution of pseudocolor renderings of the quiver plot for velocity vectors, for $\tau=0.8$, $R=\pi/3$, and $\beta=0.01,\,0.1,\,0.5$, and $\beta=1$ and [cf. Fig. F2].\\
\textcolor{blue}{\url{https://youtu.be/iBOEgMyJTW0}}
\end{itemize}
\end{document}